\documentclass[lettersize,journal]{IEEEtran}
\usepackage{amsmath,amsfonts}
\usepackage{algorithmic}
\usepackage{algorithm}
\usepackage{array}
\usepackage{textcomp}
\usepackage{stfloats}
\usepackage{url}
\usepackage{verbatim}
\usepackage{graphicx}
\usepackage{cite}
\usepackage{subcaption}
\usepackage{color, soul}

\begin{document}

\title{Reshaping the Network Data Lifecycle with Generative AI}

\author{Xuanhao Luo,
        Dongming Wu,
        Zhizhen Li,
        Xingqin Lin,~\IEEEmembership{Senior Member,~IEEE}, 
        Yuchen Liu,~\IEEEmembership{Member,~IEEE}
\thanks{X. Luo, D. Wu, Z. Li and Y. Liu are with the Department of Computer Science, North Carolina State University, USA (Email: {xluo26, dwu6, zli92, yuchen.liu}@ncsu.edu). X. Lin is with NVIDIA, USA (Email: xingqinl@nvidia.com).
}
}

\maketitle

\begin{abstract}
The growing volume, heterogeneity, and dynamics of network data pose fundamental challenges to data availability, efficiency, and utility in next-generation communication systems. This article presents a data-centric perspective on generative artificial intelligence (GenAI) for networking, organized around three interconnected stages of the network data lifecycle: augmentation, compression, and autonomous analysis. For data augmentation, conditional generative models reconstruct radio environment maps from sparse measurements, improving the availability of wireless information. For data compression, autoregressive predictive models exploit statistical redundancy in byte- and token-level sequences to enable efficient lossless compression. For autonomous analysis, large language models (LLMs) facilitate automated data annotation, anomaly detection, and interpretable network defense. Three representative case studies demonstrate the potential of GenAI, achieving 96.85\% radio map generation accuracy with only 5\% of received signal strength measurements in an indoor scenario, a 53.69\% reduction in packet data size, and a 99.34\% F1-score for log anomaly detection with LLM-based annotation of only 1.5\% of the training samples. We further discuss emerging opportunities in network foundation models and cross-stage coordination toward intelligent network data management.
\end{abstract}


\section{Introduction}

Modern communication networks continuously generate heterogeneous data across different layers of the network stack, ranging from radio-frequency (RF) measurements at the physical layer and packet streams at the network and transport layers to multimodal application data and operational logs. These data provide the foundation for network perception, communication, and intelligent management. However, their growing volume, diversity, and dynamics introduce three fundamental challenges throughout the network data lifecycle \cite{d2019survey}. First, \textbf{data availability} is constrained by limited sensing coverage, measurement budgets, and communication resources, resulting in sparse or incomplete observations of the network environment. Second, \textbf{data efficiency} becomes increasingly critical as heterogeneous network data place growing demands on bandwidth and storage resources. Third, \textbf{data utility} depends on the ability to interpret large volumes of operational data, identify abnormal network behaviors, and translate observations into actionable decisions.

Generative artificial intelligence (GenAI) offers new opportunities to address these challenges through its ability to learn complex data distributions, capture contextual dependencies, and generate task-oriented outputs. Conditional generative models can recover missing network information from partial observations, improving data availability. Autoregressive predictive models can exploit statistical redundancy in network data, enabling more efficient data representation and compression. Large language models (LLMs) can interpret network events, generate explanations, and support autonomous network operations. Together, these capabilities provide a foundation for reshaping how network data are acquired, transmitted, and utilized.

Recent surveys and tutorials have explored the integration of GenAI into various aspects of communication and networking. \cite{liu2024deep} presents a tutorial on deep generative models and introduces a framework for efficient wireless network management. \cite{du2024age} explores the use of GenAI for adaptive network management and control across protocol layers. \cite{van2024generative} surveys the applications of GenAI in physical layer communications, covering signal classification, channel estimation, and joint source-channel coding. \cite{liang2024generative} investigates GenAI-driven semantic communication architectures, technologies, and applications, while \cite{xu2024unleashing} examines the deployment of AI-generated content services through collaborative cloud-edge-mobile infrastructures. Furthermore, \cite{bovenzi2025mapping} reviews GenAI applications in network monitoring and management, including traffic generation, intrusion detection, and log analysis, while \cite{liu2024large} presents a unified workflow for applying LLMs to networking tasks.

\begin{figure*}[t]
    \centerline{\includegraphics[scale=0.7]{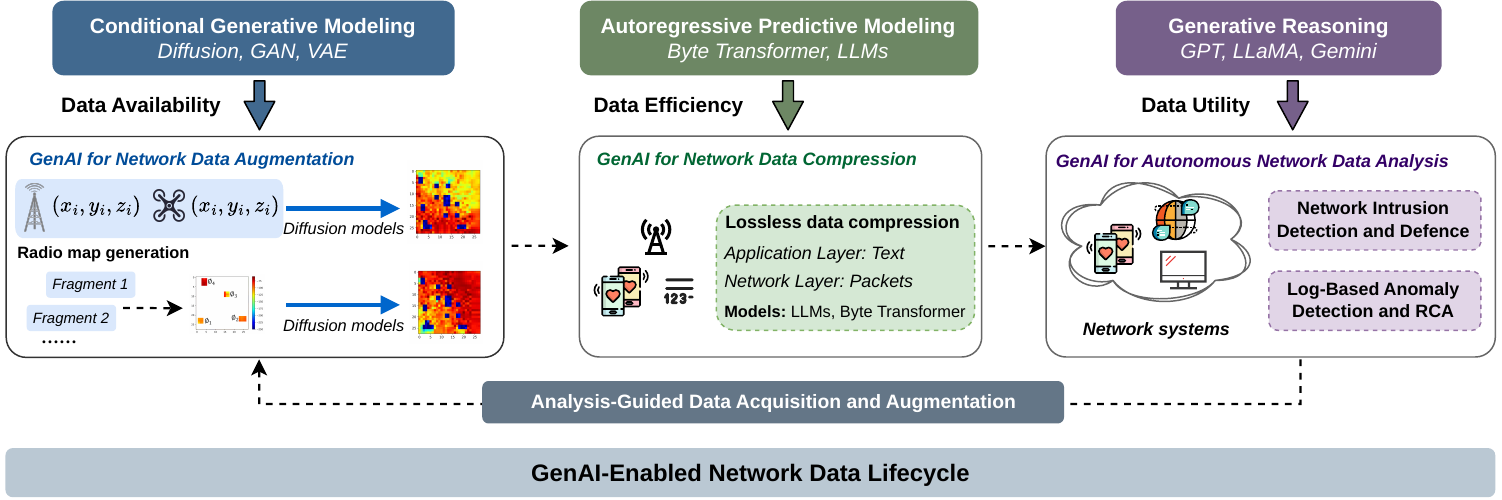}}
\caption{Overview of the GenAI-enabled network data lifecycle, encompassing data augmentation, compression, and autonomous analysis to enhance data availability, efficiency, and utility. Dashed arrows illustrate cross-stage coordination opportunities.}
    \label{framework}
\end{figure*}

Complementing these existing studies, this article presents a data-centric perspective on GenAI for next-generation networks, organizing its modeling capabilities around three interconnected stages of the network data lifecycle: \textbf{augmentation}, \textbf{compression}, and \textbf{autonomous analysis}, as illustrated in Fig.~\ref{framework}. We first provide an overview of representative network data modalities and the fundamental modeling capabilities of GenAI (Section~\ref{2}). We then explore GenAI-enabled data augmentation through radio map reconstruction from sparse measurements (Section~\ref{31}). For network data compression, we showcase autoregressive predictive models that exploit statistical redundancy in packet and textual data to enable unified rank-based lossless compression (Section~\ref{32}). For autonomous network data analysis, we investigate how LLMs can facilitate interpretable intrusion detection, autonomous defense rule generation, log anomaly detection, and root cause analysis (RCA) (Section~\ref{33}). Representative case studies further illustrate the practical benefits and trade-offs of GenAI across the network data lifecycle (Section~\ref{4}).
\section{Preliminaries and Overview}
\label{2}

\subsection{Network Data-Oriented Opportunities}

Network data exhibit diverse spatial, temporal, statistical, and semantic characteristics across different layers of the protocol stack. These characteristics, together with the availability of large-scale datasets, provide diverse opportunities for applying GenAI to network data management.

\textbf{Radio-Environment Maps (REMs):} REMs describe the spatial distribution of signal strength or channel quality in a wireless environment, often represented as 2D or 3D matrices. They are used in coverage optimization, beamforming, and network deployment. Existing REM datasets are primarily constructed through propagation simulations and RF measurement campaigns. Their spatial characteristics make them well-suited for generative modeling, enabling radio map reconstruction from sparse received signal strength (RSS) measurements or environmental information.

\textbf{Packet Data:} At the network and transport layers, packet traces contain byte-level payloads, protocol header fields such as IP addresses, port numbers, and TCP flags, along with temporal metadata such as timestamps and packet intervals. Public traffic repositories provide extensive packet traces, particularly protocol headers and temporal information. In practical scenarios such as Internet of Things (IoT) and wireless sensor networks, packet data may exhibit substantial statistical redundancy due to repetitive control messages, status reports, and structured payloads. These characteristics provide opportunities for context-aware predictive modeling and lossless compression to reduce transmission and storage overhead.

\textbf{Application-Layer Multimodal Data:} At the application layer, communication systems carry diverse data modalities, including text, images, audio, and video. These modalities benefit from mature and widely available datasets developed by the broader AI community. The increasing volume of multimedia traffic motivates efficient compression and semantic communication strategies. By learning statistical patterns and semantic representations across different modalities, GenAI can facilitate efficient data transmission while preserving information relevant to downstream applications.

\textbf{Log Data:} Network logs record events and operational states of networking components such as routers, switches, firewalls, and protocol stacks, including connection attempts, routing updates, authentication events, packet drops, and error reports. Public log collections provide established benchmarks for automated log analytics, with annotations available for selected datasets. These data are typically semi-structured, combining predefined fields with textual descriptions. Their semantic and sequential characteristics provide opportunities for GenAI-enabled anomaly detection, root cause analysis, and automated network management.

\begin{figure*}[htbp]
\centerline{\includegraphics[width=0.99\linewidth]{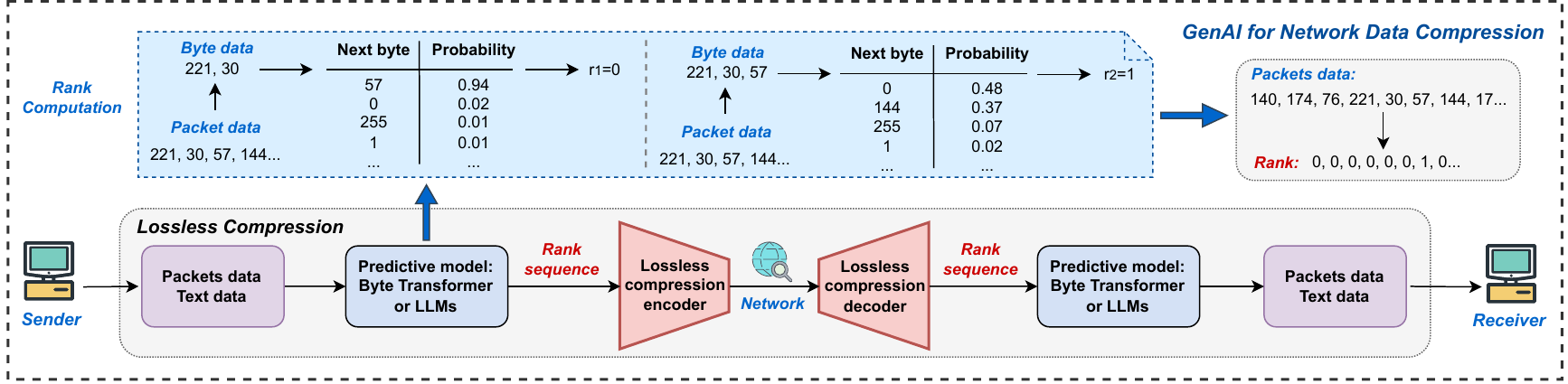}}
\caption{{GenAI-enabled unified pipeline of rank-based lossless network data compression.}}
\label{fig2}
\end{figure*}

\subsection{Overview of GenAI Models}

GenAI offers diverse modeling capabilities for processing heterogeneous network data. From a data-centric perspective, we organize these capabilities into three categories: conditional generative modeling, autoregressive predictive modeling, and generative reasoning. These capabilities can be realized through different model architectures and learning paradigms. For instance, Transformers provide an attention-based architecture underlying many LLMs, while foundation models broadly refer to models pre-trained on extensive data and adaptable to diverse downstream tasks, including both linguistic and non-linguistic applications.

{\textbf{Conditional Generative Modeling:}} Conditional generative models learn to generate data consistent with observed inputs or specified conditions. Representative approaches include generative adversarial networks (GANs), variational autoencoders (VAEs), and diffusion models. A diffusion model gradually perturbs data with noise through a forward process $q(x_t | x_{t-1})$ and learns a reverse denoising process to recover the underlying data distribution. By conditioning generation on partial observations or environmental information, these models can support various networking tasks, including radio environment map reconstruction, wireless signal recovery, sensor data imputation, and synthetic traffic generation.

{\textbf{Autoregressive Predictive Modeling:}} Autoregressive models capture sequential dependencies by factorizing a data distribution as $p(x_{1:n}) = \prod_{i=1}^{n} p(x_i | x_{<i})$. Transformer-based models are particularly suited to this paradigm, as their self-attention mechanisms capture long-range dependencies across data sequences. By estimating the probability distribution of upcoming bytes, tokens, or measurements, autoregressive models can exploit the statistical redundancy and temporal structures inherent in network data. These capabilities enable applications such as predictive lossless compression, network traffic forecasting, and synthetic packet generation.

{\textbf{Generative Reasoning:}} Pre-trained LLMs, such as GPT and LLaMA, leverage learned linguistic knowledge and contextual information to generate task-oriented responses. Beyond next-token prediction, instruction tuning and in-context learning enable LLMs to interpret heterogeneous inputs, analyze relationships between network events, and generate explanations or actionable recommendations. When integrated with network-specific knowledge and external tools, these models can support log-based anomaly detection, root cause analysis, intrusion detection, and autonomous network management.
\section{GenAI-Enabled Network Data Lifecycle}
\label{3}

Building on the modeling capabilities introduced in Section~\ref{2}, we explore how GenAI reshapes the network data lifecycle through augmentation, compression, and autonomous analysis. These three stages address data availability, efficiency, and utility, respectively, across different layers of the network stack, as illustrated in Fig.~\ref{framework}.

\subsection{GenAI for Network Data Augmentation}
\label{31}

Data augmentation improves network data availability by recovering missing information and generating additional data from limited observations. In wireless networks, constructing accurate REMs requires dense RF measurements to characterize spatial signal variations. Conventional approaches rely on extensive measurement campaigns or computationally intensive ray-tracing simulations. Generative modeling offers a data-driven alternative by learning the underlying spatial characteristics of wireless propagation from existing radio maps.

Diffusion models enable conditional REM generation through a progressive denoising process. During training, the model learns the distribution of radio maps by recovering clean signal distributions from progressively perturbed samples. During inference, partial RSS measurements or access point locations serve as conditional inputs that guide the generation process toward spatially consistent radio maps~\cite{luo2025denoising}. By exploiting learned spatial dependencies and propagation patterns, this approach reconstructs missing radio information from sparse observations, supporting network planning, coverage optimization, and interference management with reduced measurement requirements.

\textbf{Open Problems and Directions:} GenAI-driven REM augmentation faces generalization challenges due to heterogeneous propagation conditions and dynamic network environments. Promising directions include incorporating \emph{physics-informed constraints} to improve physical consistency across deployment scenarios and \emph{uncertainty-guided generation} to identify low-confidence regions under sparse measurements or distribution shifts.

\begin{figure*}[htbp]
\centerline{\includegraphics[width=0.99\linewidth]{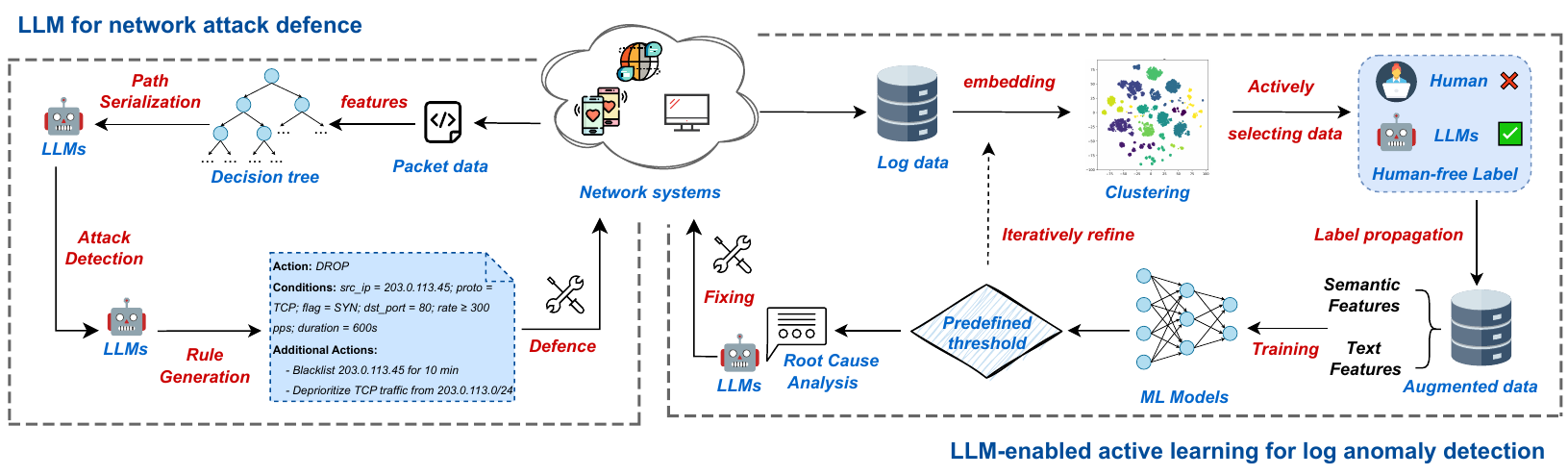}}
\vspace{-1mm}
\caption{LLM-enabled network data analysis for anomaly detection, root cause analysis, and automated defense.}
\label{fig3}
\vspace{-2mm}
\end{figure*}

\subsection{GenAI for Rank-Based Network Data Compression}
\label{32}

GenAI improves network data efficiency by exploiting statistical redundancy and contextual dependencies in heterogeneous data. Autoregressive Transformer models provide a unified approach to lossless compression by transforming structured \textit{byte-} or \textit{token-level} sequences into more compressible rank sequences, as illustrated in Fig.~\ref{fig2}.

\subsubsection{Packet Data Compression at the Network Layer}

Given a sequence of packet bytes, a Transformer-based predictive model estimates the probability distribution over all 256 possible byte values at each step based on the preceding context. The actual next byte is mapped to a rank $r_i$, corresponding to its position in the descending order of predicted probabilities. As illustrated in Fig.~\ref{fig2}, if the actual byte matches the most probable prediction, its rank is zero. Accurate predictions produce rank sequences concentrated around small values, reducing their entropy and facilitating efficient compression using conventional lossless compressors such as zlib~\cite{luo2025unified}.

At the receiver, the compressed bitstream is first decoded into a rank sequence. Using the shared predictive model and the previously reconstructed bytes as context, the receiver reproduces the same probability ranking and sequentially recovers each original byte from its transmitted rank. Since the rank transformation establishes a one-to-one mapping between byte values and their ranks at each prediction step, the original byte sequence can be exactly reconstructed as long as the sender and receiver maintain consistent rank orderings. This ensures lossless recovery regardless of the prediction accuracy of the model.

\subsubsection{Textual Data Compression at the Application Layer}

The same predictive compression principle can be extended from packet bytes to textual tokens using LLMs~\cite{valmeekam2023llmzip}. Textual data are first tokenized, and the LLM estimates the probability distribution over its vocabulary based on preceding tokens. The resulting token ranks can then be compressed and reconstructed using the same encoding and decoding principles. By capturing linguistic structures and semantic dependencies, LLMs extend predictive lossless compression to diverse textual content at the application layer.

\textbf{Open Problems and Directions:} Practical deployment of GenAI-enabled lossless compression requires synchronized predictive models across communication endpoints. Model version negotiation, consistent tokenization, and deterministic rank ordering are essential for reliable decoding. Model distribution and updates also introduce communication and storage overhead, motivating adaptive model selection and fallback mechanisms to conventional compression. Furthermore, \emph{lightweight model architectures}, \emph{model compression}, and \emph{hardware--software co-design} can support efficient encoding and decoding on resource-constrained network devices.

\subsection{GenAI for Autonomous Network Data Analysis}
\label{33}

GenAI enhances network data utility by transforming heterogeneous network observations into actionable knowledge. LLMs can leverage contextual understanding and reasoning capabilities to support anomaly detection, root cause analysis, and automated network defense. Fig.~\ref{fig3} illustrates two representative pipelines for log-based anomaly detection and network intrusion detection.

\subsubsection{LLMs for Log-Based Anomaly Detection and Root Cause Analysis}
\label{sec alpha}


Network log analysis relies on annotated data and domain knowledge to identify abnormal system behaviors. To reduce manual labeling efforts and the number of LLM queries, we explore an LLM-enabled active learning framework~\cite{luo2025alpha}, as illustrated on the right side of Fig.~\ref{fig3}. Raw log entries are embedded using a pretrained Transformer encoder and clustered based on semantic similarities. A small subset of representative samples from each cluster is selected and annotated by LLMs through few-shot prompting. The generated labels are propagated to similar log entries through majority voting, enabling large-scale data annotation with a limited LLM annotation budget. The resulting labeled data are used to train lightweight classifiers, such as support vector machines (SVMs) and logistic regression (LR), for subsequent anomaly detection without invoking LLMs for every incoming log entry. When validation performance falls below a predefined threshold, the framework iteratively selects and labels additional samples to refine the classifiers.

Beyond anomaly detection, LLMs can interpret detected anomalies by analyzing relevant log messages and network context, generating RCA reports that describe potential causes and recommend corrective actions. This approach connects automated data annotation, anomaly detection, and interpretive analysis within a unified network management pipeline.

\subsubsection{LLMs for Network Intrusion Detection and Autonomous Defense}

Conventional intrusion detection models identify malicious traffic based on packet-level features, while translating detection results into actionable defense policies remains challenging~\cite{abdulganiyu2024towards}. Decision trees provide interpretable classification logic through hierarchical decision rules, offering a structured source of knowledge for LLM-based reasoning.

As illustrated on the left side of Fig.~\ref{fig3}, we envision a framework that integrates decision tree-based detection with LLM-based reasoning. Root-to-leaf decision paths are serialized into interpretable token sequences and provided to an LLM together with packet-level features and contextual information. These serialized paths provide explicit decision logic to guide threat identification and interpretation. Based on the detected threat and its associated decision paths, the LLM can generate structured defense rules, specifying filtering conditions, mitigation actions, and policy priorities for programmable network devices. This approach bridges intrusion detection and network defense by transforming learned classification logic into actionable network policies.

\textbf{Open Problems and Directions:} Network logs and packet traces often contain sensitive operational information, motivating \emph{privacy-preserving inference} and controllable information-filtering mechanisms. Another promising direction is \emph{trustworthy generative reasoning}, which integrates network-specific knowledge, policy constraints, and automated rule verification to improve the reliability of generated diagnoses and defense policies.

\subsection{Cross-Cutting Challenges and Directions}

\textbf{Network Foundation Models:} Existing GenAI approaches typically employ task-specific models for data augmentation, compression, and analysis. An emerging research direction is to develop network foundation models that learn transferable representations across heterogeneous network data, including RF measurements, packet sequences, and operational logs. Shared model components and efficient task-specific adaptation can facilitate knowledge transfer across network applications while reducing the overhead of model training, adaptation, and deployment.

\textbf{Cross-Stage Coordination:} The three stages of the network data lifecycle exhibit inherent interdependencies. Data augmentation improves information availability, while compression determines the communication resources required to deliver this information for downstream analysis. The outcomes of network analysis can further guide subsequent data acquisition and augmentation. Coordinating these stages under shared communication and computational constraints opens new opportunities for jointly optimizing data availability, efficiency, and utility. Such coordination can transform independent GenAI applications into an integrated and adaptive network data management framework.
\section{Case Studies and Evaluations}
\label{4}

\subsection{Diffusion Model for REM Generation from Sparse RSS Measurements}

\begin{figure}[tbp]
    \centerline{\includegraphics[width=0.98\linewidth]{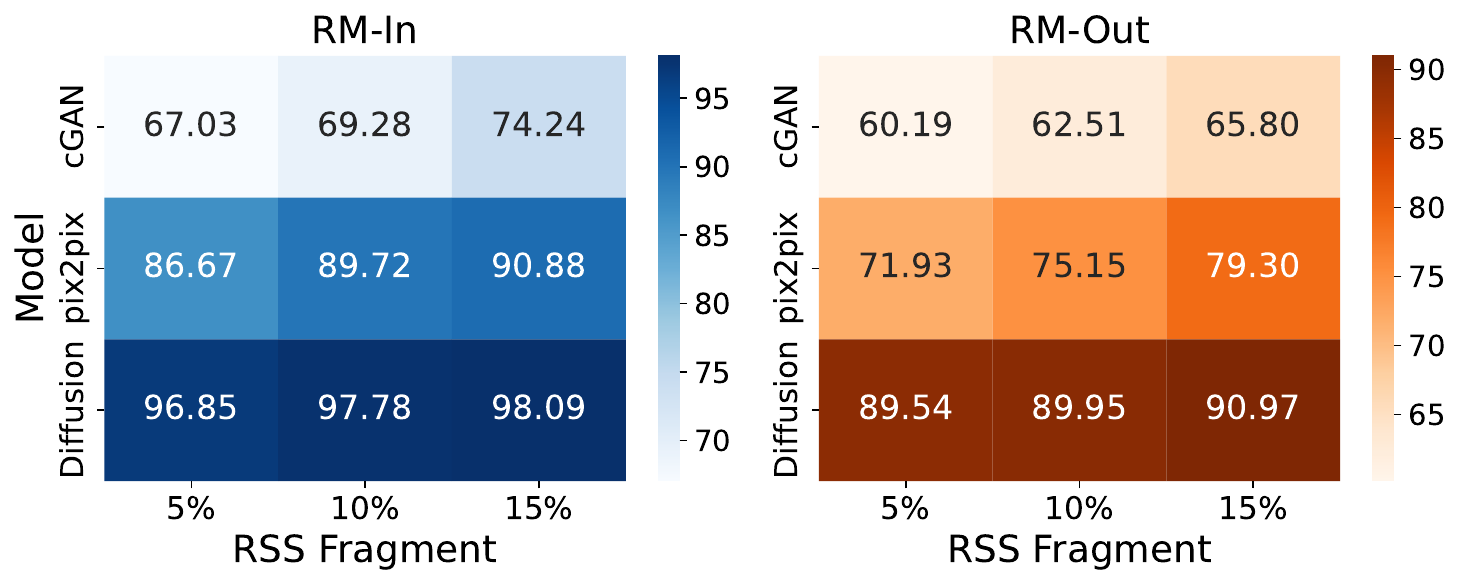}}
    \caption{REM generation accuracy under different RSS fragment ratios at an ETR of 10\%. }
    \label{heatmap}
\end{figure}

To illustrate how GenAI improves network data availability, we consider a case study on conditional diffusion-based REM reconstruction. Following the framework introduced in Section~\ref{31}, we evaluate the approach on two ray-tracing datasets generated using Wireless InSite\textsuperscript{\textregistered}: \textbf{RM-In}, containing approximately 30,000 REMs for 60\,GHz indoor millimeter-wave WLANs, and \textbf{RM-Out}, containing approximately 26,000 REMs for 3.7\,GHz outdoor sub-6\,GHz cellular networks. The diffusion model employs a U-Net-based denoising backbone with 400 diffusion steps. The model is trained for 100 epochs using the Adam optimizer with a learning rate of $10^{-4}$.

We evaluate REM reconstruction using 5\%, 10\%, and 15\% of the RSS measurements as conditional inputs. Generation accuracy is evaluated at an error tolerance rate (ETR) of 10\%, which specifies the maximum allowable percentage deviation between reconstructed and ground-truth RSS values. Two representative conditional generative models, conditional GAN (cGAN) and pix2pix, are selected as baselines, with pix2pix incorporating an additional L1 reconstruction loss. All three models employ the same condition encoder architecture for RSS fragment feature extraction.

As shown in Fig.~\ref{heatmap}, the diffusion model consistently outperforms both baselines across all RSS fragment ratios and both datasets. For RM-In, it achieves 96.85\% accuracy with only 5\% of the RSS measurements, compared to 86.67\% for pix2pix and 67.03\% for cGAN. For RM-Out, the model achieves 90.97\% accuracy using 15\% of the measurements, outperforming pix2pix and cGAN by 11.67 and 25.17 percentage points, respectively. These results highlight the effectiveness of iterative denoising in reconstructing spatial signal distributions from sparse observations. The multi-step nature of diffusion generation also introduces additional inference overhead, motivating accelerated diffusion sampling for resource-efficient REM reconstruction.

\subsection{Rank-Based Transformer for Lossless Packet Compression}

This case study illustrates how autoregressive predictive modeling improves network data efficiency through rank-based lossless packet compression. Following the framework introduced in Section~\ref{32}, raw packet data are transformed into rank sequences and subsequently compressed using the conventional lossless compressor zlib. We evaluate four Transformer models with parameter sizes of 0.5M, 5M, 55M, and 103M using the CICIoMT2024 dataset~\cite{dadkhah2024ciciomt2024}, which contains wireless traffic collected from diverse Internet of Medical Things (IoMT) devices. Approximately 31{,}000 benign Wi-Fi packets are extracted, with 18{,}192 packets used for model training and 2{,}560 packets for evaluation.

\begin{figure}[tbp]
    \centerline{\includegraphics[width=\linewidth]{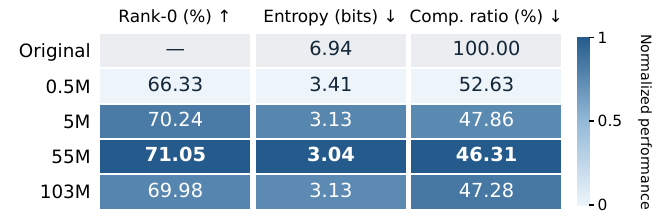}}
    \caption{Rank-0 frequency, entropy, and lossless packet compression ratio across different model sizes. 
    Colors indicate independently normalized performance for each metric across the four model variants.
    }
    \label{bytetrans}
\end{figure}

As shown in Fig.~\ref{bytetrans}, all four models assign rank zero to over 66\% of the evaluated bytes, indicating the ability of autoregressive models to capture statistical redundancy in network packets. The 55M model achieves the highest rank-0 frequency of 71.05\% and reduces the entropy of the original byte sequences from 6.94 to 3.04 bits, corresponding to a reduction of 56.2\%. This reduction in entropy facilitates lossless compression, with the 55M model achieving the lowest compression ratio of 46.31\%, reducing the total data size by 53.69\%.

The 5M model achieves a comparable compression ratio of 47.86\% with 11 times fewer parameters than the 55M model. Increasing the model size to 103M provides no further compression gains. These results highlight the potential of leveraging lightweight autoregressive models for efficient network data transmission and storage in resource-constrained IoT and edge environments.

\subsection{LLMs for Autonomous Log-Based Anomaly Detection}

To illustrate how GenAI enhances network data utility, we consider a case study on LLM-enabled active learning for network anomaly detection~\cite{luo2025alpha}. Following the framework introduced in Section~\ref{33}, we compare lightweight anomaly detectors trained on human-annotated and LLM-annotated data. We adopt the Thunderbird log dataset~\cite{oliner2007supercomputers}, a real-world system log corpus collected from a large-scale computing environment. We use 5,000 log entries for training and evaluate both annotation approaches on the same test set containing 3,000 benign and 2,000 anomalous log entries.

The log entries are first transformed into semantic vectors using OpenAI's \texttt{text-embedding-ada-002} model and clustered into $k=15$ groups using K-means, with the number of clusters determined through elbow and silhouette analysis. For each cluster, the five log entries closest to its centroid are selected and annotated by GPT-4o using a refined few-shot prompt. The cluster label is determined through majority voting and propagated to the remaining samples. 
By querying the LLM to annotate only 75 representative logs (1.5\% of the training set), the framework generates labels for all 5,000 training samples through cluster-based label propagation.

\begin{figure}[tbp]
    \centerline{\includegraphics[width=0.85\linewidth]{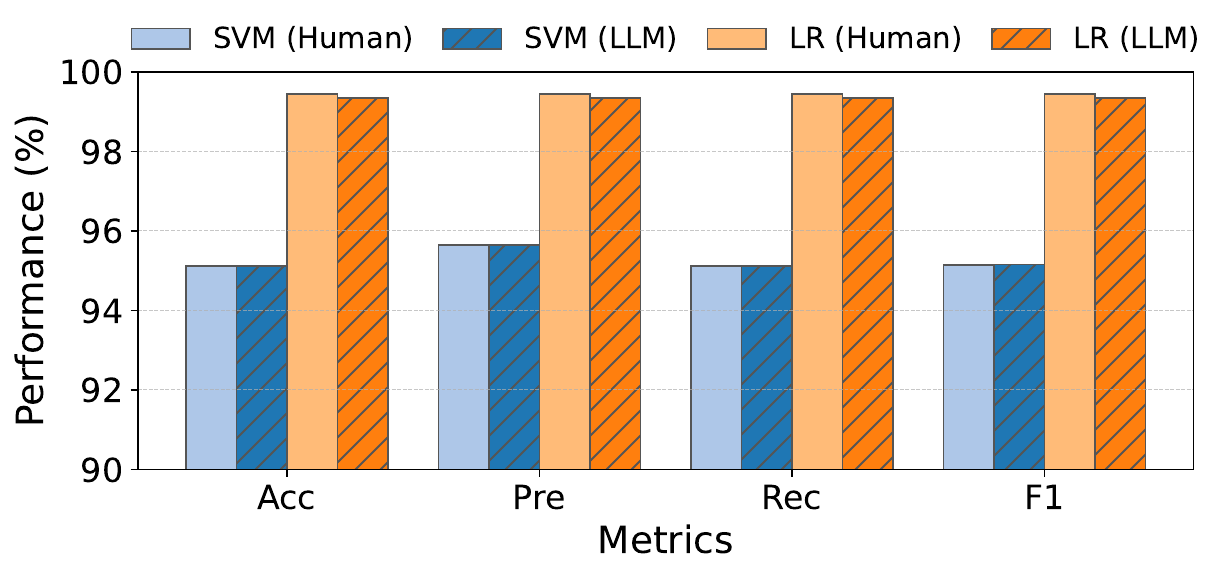}}
    \caption{Anomaly detection performance of lightweight classifiers trained on human-annotated and LLM-annotated logs.}
    \label{alpha}
\end{figure}

Using the two annotated training sets, we train SVM and LR classifiers and compare their detection performance. As shown in Fig.~\ref{alpha}, both annotation approaches achieve comparable performance across the evaluated metrics. In particular, LR trained on LLM-generated labels achieves 99.34\% accuracy and 99.34\% F1-score. These results demonstrate that combining LLM-based annotation with semantic clustering and label propagation can substantially reduce manual labeling requirements while maintaining anomaly detection performance. Furthermore, by employing lightweight classifiers for subsequent anomaly detection, the framework enables scalable log analysis without invoking LLMs for every incoming log entry.

\section{Conclusion}

This article presents a data-centric perspective on GenAI for next-generation networks, exploring its capabilities across data augmentation, compression, and autonomous analysis. Through three representative case studies, we illustrate how conditional generative modeling improves data availability, autoregressive predictive modeling enhances data efficiency, and LLM-based reasoning supports automated network data analysis. Looking forward, the development of reusable network foundation models and coordinated optimization across the network data lifecycle offers promising opportunities for integrating these capabilities into scalable, efficient, and autonomous network management systems.

\bibliographystyle{IEEEtran}
\bibliography{reference}

\vfill

\end{document}